\documentclass[journal=jctcce,manuscript=article]{achemso}
\setkeys{acs}{articletitle=true,doi=false,email=true}
\usepackage{amsmath,amssymb,booktabs}
\usepackage{tikz}
\usetikzlibrary{arrows.meta}
\usepackage[hidelinks]{hyperref}
\allowdisplaybreaks

\newcommand{\trans}{\mathsf{T}}

\title{Shared Spin-String Factors for Matrix-Free Hamiltonian--Vector Products in~Configuration~Interaction}
\author{Xiaopeng Li}
\affiliation{State Key Laboratory of Precision and Intelligent Chemistry, University of Science and Technology of China, Hefei, Anhui 230026, China}
\author{Yi Fan}
\affiliation{State Key Laboratory of Precision and Intelligent Chemistry, University of Science and Technology of China, Hefei, Anhui 230026, China}
\author{Jie Liu}
\email{liujie86@ustc.edu.cn}
\affiliation{Hefei National Laboratory, University of Science and Technology of China, Hefei~230088,~China}
\author{Zhenyu Li}
\email{zyli@ustc.edu.cn}
\affiliation{Hefei National Laboratory, University of Science and Technology of China, Hefei~230088,~China}
\alsoaffiliation{State Key Laboratory of Precision and Intelligent Chemistry, University of Science and Technology of China, Hefei, Anhui 230026, China}
\author{Jinlong Yang}
\affiliation{Hefei National Laboratory, University of Science and Technology of China, Hefei~230088,~China}
\alsoaffiliation{State Key Laboratory of Precision and Intelligent Chemistry, University of Science and Technology of China, Hefei, Anhui 230026, China}

\begin{document}
\begin{abstract}
We develop a two-layer singular value decomposition of the electronic Hamiltonian to identify spin-string factors shared by different excitations in matrix-free full configuration interaction. For real spatial orbitals, we show that all mixed-spin double excitations involving the same $\alpha$ orbital pair share a single $\alpha$ factor, regardless of the accompanying $\beta$ transition. Across six molecules, BinSim achieved single-thread speedups of $4.54$--$11.17\times$ over the standard symmetry-adapted PySCF contraction for Hamiltonian--vector products. In a parallel complete active space self-consistent field calculation on the chromium dimer, replacing the PySCF contraction with BinSim reduced the overall optimization time by a factor of 128.
\end{abstract}

\section{Introduction}
\label{sec:introduction}
In full configuration interaction (FCI), each Davidson iteration requires the action of the electronic Hamiltonian on a trial vector of determinant amplitudes~\cite{Davidson1975,Knowles1984,Knowles1989}. The resulting vector, often called the $\sigma$ vector, has one entry for every determinant in the chosen orbital, electron-number, and symmetry sector. At fixed orbitals, the CI vector changes from one application to the next while the integrals and the allowed transitions remain the same. In complete active space self-consistent field (CASSCF) calculations, orbital optimization changes the integrals, but symmetry-preserving rotations leave the allowed transitions between occupation strings intact~\cite{Roos1980,Siegbahn1981,WernerKnowles1985,Sun2017CASSCF}. The cost of forming the complete $\sigma$ vector therefore depends in part on which quantities can be reused across CI iterations and orbital updates.

Direct CI exploits the Slater--Condon rules to restrict the Hamiltonian action to determinants connected by at most two excitations~\cite{Slater1929,Condon1930,Roos1972}. Determinant-based algorithms organize CI coefficients as blocks of $\alpha$ and $\beta$ occupation strings. Single-spin excitation lists encode the destination strings and fermionic signs, and the same list can serve many strings of the opposite spin~\cite{Knowles1984,Olsen1988}. Symmetry blocking and intermediate tensors allow parts of the $\sigma$ build to be expressed as matrix products~\cite{Vogiatzis2017}. Distributed implementations and the reuse of local excitation lists have extended the size of accessible CI spaces~\cite{Gao2024,Shayit2025}. The present work retains all amplitudes in the selected FCI sector and studies the functions that weight these transitions.

Fermion-to-qubit mappings used in quantum simulation provide a way to identify common weights~\cite{Jordan1928,Whitfield2011,Seeley2012,McArdle2020}. In the binary symplectic representation, one mask describes which occupations a Pauli string flips and a second mask determines its sign on a given source string~\cite{Gottesman1997,DehaeneDeMoor2003}. Grouping terms with the same flip gives one permutation with an occupation-dependent amplitude~\cite{Barash2024}. In previous work, we used a singular value decomposition (SVD) within each such group to express its amplitude as a sum of products of $\alpha$ and $\beta$ functions~\cite{LiPauli}. Evaluating those functions in batches bounds the working memory, but different groups can still evaluate the same single-spin function repeatedly.

For a fixed $\alpha$ flip and excitation type, how many independent $\alpha$ functions are needed across all compatible $\beta$ partners? The ranks of the individual groups alone cannot answer this question. We determine the minimum common dimension from the span of the group factors in the Pauli coefficient space. A second SVD constructs a basis for this span, leaving each group with its own coupling matrix. For a Coulomb Hamiltonian in real spatial orbitals, we show that all mixed-spin groups with the same flip on a given axis share a single spin-string factor on that axis. Complex orbitals can require two independent factors.

We implement these shared factors in BinSim and check the full product vectors against independent PySCF determinant contractions for five molecules. We quantify the reduction in tabulated phase entries for $\mathrm{N}_2$ and measure product times and memory use on multicore CPUs. Finally, we use the analytic real-orbital factors in $\mathrm{Cr}_2$ CASSCF calculations to measure the cost of updating the weights as the orbitals change.

\section{Theory}
\label{sec:theory}

\subsection{Molecular electronic Hamiltonian}
\label{sec:hv-space}
For $n$ spatial orbitals, the electronic Hamiltonian is written in chemists' integral notation as
\begin{equation}
 H=E_0 I+\sum_{ij\sigma}h_{ij}a^\dagger_{i\sigma}a_{j\sigma}
 +\tfrac12\sum_{ijkl\sigma\sigma'}(ij|kl)
 a^\dagger_{i\sigma}a^\dagger_{k\sigma'}a_{l\sigma'}a_{j\sigma}.
 \label{eq:electronic}
\end{equation}
Here $h_{ij}$ and $(ij|kl)$ are the one- and two-electron integrals, respectively, and $E_0$ contains the scalar energy contributions. The $\alpha$ spin orbitals are placed before the $\beta$ spin orbitals, with the same spatial orbital order within each spin block. The Jordan--Wigner transformation assigns one occupation qubit to each spin orbital. Using $j$ to index the spin orbitals, the creation and annihilation operators are mapped as~\cite{Jordan1928,Whitfield2011}
\begin{equation}
 a_j^\dagger\ \mapsto\ \tfrac12(X_j-\mathrm{i}Y_j)\prod_{\ell<j}Z_\ell,
 \qquad
 a_j\ \mapsto\ \tfrac12(X_j+\mathrm{i}Y_j)\prod_{\ell<j}Z_\ell .
 \label{eq:jw-ladder}
\end{equation}
The product of $Z$ operators gives the fermionic sign determined by the occupied spin orbitals with indices smaller than $j$. Applying this transformation to Eq.~\eqref{eq:electronic} gives a Pauli expansion on $2n$ qubits.

A determinant $|a,b\rangle$ is specified by the occupation strings $a\in\mathcal S_\alpha$ and $b\in\mathcal S_\beta$, where $\mathcal S_\sigma$ contains all strings with $m_\sigma$ electrons. Let $\Omega$ denote the set of determinant pairs, restricted to a molecular point-group symmetry sector when required. With $P_\Omega$ the projector onto this determinant space, the Hamiltonian--vector product is $y=P_\Omega H P_\Omega v$, where $v_{a,b}$ are arbitrary CI coefficients on $\Omega$.

\subsection{Binary symplectic representation}
\label{sec:pauli-binary}
For a system of $N$ qubits, the binary symplectic representation specifies a Pauli string by two binary vectors $x,z\in\mathbb F_2^N$ and a separate overall phase~\cite{Gottesman1997,DehaeneDeMoor2003,LiPauli}. The single-qubit pairs $(x_j,z_j)=(0,0),(1,0),(0,1),(1,1)$ represent $I,X_j,Z_j,Y_j$, respectively. Using $Y_j=\mathrm{i}X_jZ_j$, we define the ordered Pauli basis and its relation to the standard Hermitian Pauli strings as
\begin{equation}
 \mathcal P(x,z)=X^x Z^z=\bigotimes_{j=1}^{N}
      \bigl(X_j^{x_j}Z_j^{z_j}\bigr),\qquad
 P_{x,z}=\mathrm{i}^{\,|x\land z|}\mathcal P(x,z).
 \label{eq:binary-pauli}
\end{equation}
Here $|x\land z|=\sum_j x_jz_j$ counts the qubits on which the operator is $Y$. For a string with an additional overall phase $\mathrm{i}^\gamma$, the combined factor $\mathrm{i}^{\gamma+|x\land z|}$ is included in its coefficient in the ordered basis.

The symbol $\oplus$ denotes bitwise addition modulo two, and binary dot products are also evaluated modulo two. Moving $Z^z$ past $X^{x'}$ gives the multiplication rule
\begin{equation}
 \mathcal P(x,z)\mathcal P(x',z')
 =(-1)^{z\cdot x'}\mathcal P(x\oplus x',z\oplus z').
 \label{eq:binary-pauli-product}
\end{equation}
The commutation relation is determined by the binary symplectic form
\begin{equation}
 \omega\bigl((x,z),(x',z')\bigr)=x\cdot z'+z\cdot x'\quad\bmod 2.
 \label{eq:binary-pauli-symplectic}
\end{equation}
The two strings commute when $\omega=0$ and anticommute when $\omega=1$.

The ordered Pauli operators satisfy the orthogonality relation
\begin{equation}
 2^{-N}\operatorname{Tr}\!\bigl[\mathcal P(x,z)^\dagger
                  \mathcal P(x',z')\bigr]
 =\delta_{x,x'}\delta_{z,z'} .
\end{equation}
The $4^N$ operators therefore form a complete basis, and any operator can be written uniquely as $A=\sum_{x,z}c_{x,z}\mathcal P(x,z)$. On an occupation state $|s\rangle$, with $s\in\mathbb F_2^N$, $Z^z$ supplies an occupation-dependent sign and $X^x$ flips the bits selected by $x$, giving
\begin{equation}
 \mathcal P(x,z)|s\rangle=(-1)^{z\cdot s}|s\oplus x\rangle.
 \label{eq:binary-pauli-action}
\end{equation}
For a source state $|s\rangle$ and a target state $|t\rangle$, all contributing Pauli terms have the same flip mask $x=s\oplus t$. Their contributions differ through their coefficients and parity masks, so the matrix element is
\begin{equation}
 \langle t|A|s\rangle=\sum_z c_{s\oplus t,z}(-1)^{z\cdot s}.
 \label{eq:binary-pauli-matrix-element}
\end{equation}

With the $\alpha$-then-$\beta$ orbital ordering, the flip and parity masks can each be separated into their two spin components. Each Pauli operator then becomes a tensor product of ordered Pauli operators acting on the $\alpha$ and $\beta$ occupation strings. By Eq.~\eqref{eq:binary-pauli-matrix-element}, terms with the same joint flip mask $g=(p_g,q_g)$ are grouped as
\begin{equation}
 H=\sum_g\sum_{z,w} M_g[z,w]\,
       \mathcal P_\alpha(p_g,z)\otimes\mathcal P_\beta(q_g,w).
 \label{eq:pauli-slice}
\end{equation}
Every term in group $g$ maps a source determinant $(a,b)$ to $(a\oplus p_g,b\oplus q_g)$ and contributes the sign $(-1)^{z\cdot a+w\cdot b}$ from Eq.~\eqref{eq:binary-pauli-action}. The rows and columns of $M_g$ therefore correspond to the $\alpha$ and $\beta$ parity masks, respectively. These coefficient matrices are defined by the unique Pauli expansion on the full occupation space. Projection onto $\Omega$ retains only transitions for which both the source and target determinants belong to the chosen CI space.

\subsection{Two-layer singular value decomposition}
\label{sec:shared-svd}

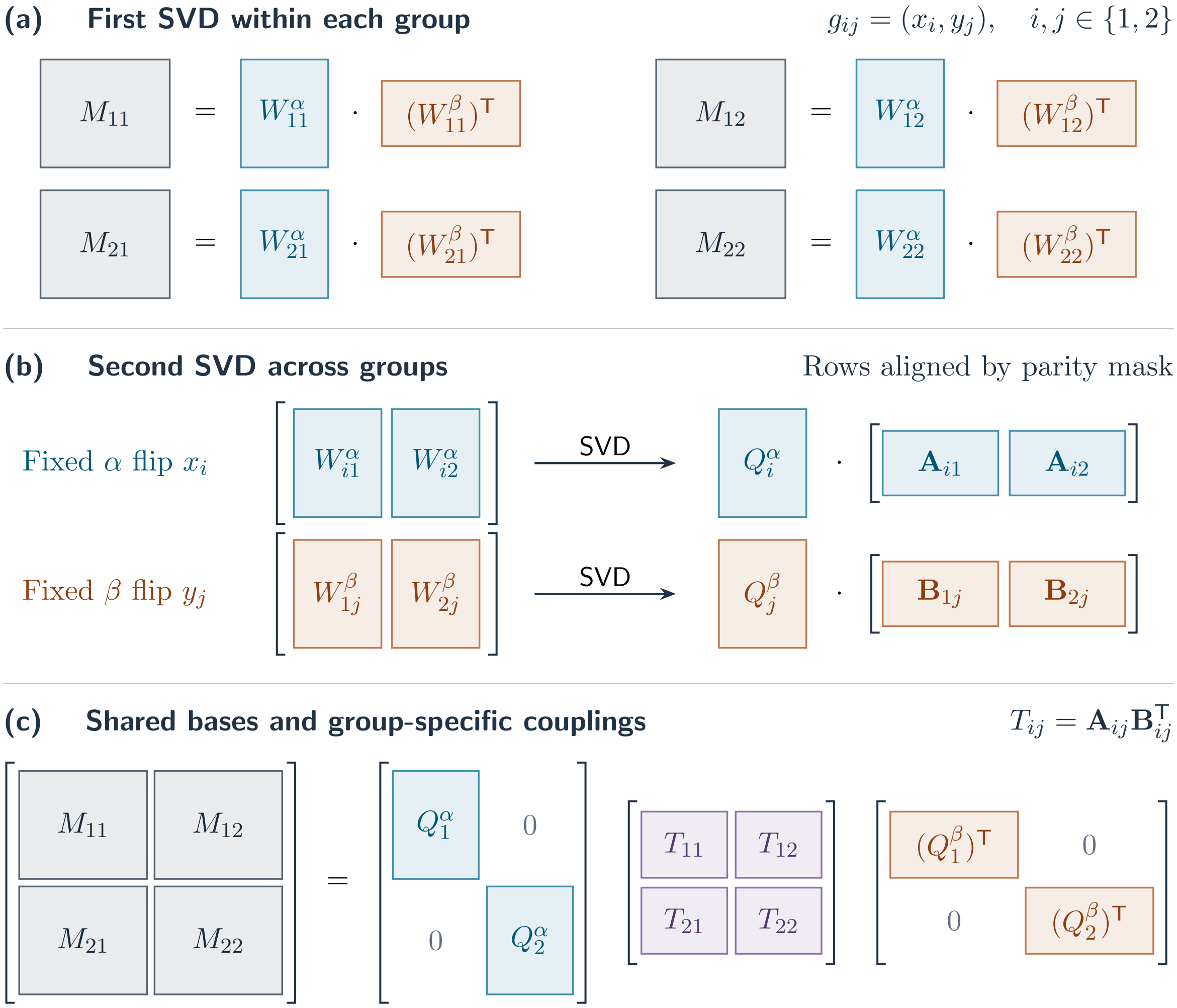
\begin{figure}[htbp]
  \centering
\begin{tikzpicture}[x=1cm,y=-1cm,inner sep=0pt,outer sep=0pt,
    font=\small,
    heading/.style={anchor=west,font=\sffamily\bfseries\small,text=ink},
    note/.style={anchor=east,text=ink},
    flow/.style={-{Stealth[length=2.1mm]},draw=ink,line width=.8pt},
    rule/.style={draw=ink!30,line width=.5pt}]
  \definecolor{ink}{HTML}{203346}
  \definecolor{aspin}{HTML}{006B92}
  \definecolor{bspin}{HTML}{AF4B12}
  \definecolor{core}{HTML}{67438F}
  \newcommand{\svdblock}[6]{%
    \path[draw=#5!75,fill=#5!10,line width=.65pt]
      (#1-#3/2,#2-#4/2) rectangle (#1+#3/2,#2+#4/2);
    \node[text=#5!82!black] at (#1,#2) {$#6$};}
  \newcommand{\svdbracket}[4]{%
    \draw[ink,line width=.75pt] (#1+.11,#3) -| (#1,#4) -- (#1+.11,#4)
                                  (#2-.11,#3) -| (#2,#4) -- (#2-.11,#4);}
  \node[heading] at (0,0) {(a) \quad First SVD within each group};
  \node[note] at (15.4,0) {$g_{ij}=(x_i,y_j),\quad i,j\in\{1,2\}$};
  \foreach \i/\y in {1/1.22,2/2.94}{
    \foreach \j/\x in {1/0.49,2/8.59}{
      \begin{scope}[shift={(\x,\y)}]
        \svdblock{.85}{0}{1.7}{1.42}{ink}{M_{\i\j}}
        \node at (2.17,0) {$=$};
        \svdblock{3.21}{0}{1.15}{1.42}{aspin}{W_{\i\j}^{\alpha}}
        \node at (4.14,0) {$\cdot$};
        \svdblock{5.40}{0}{1.82}{.86}{bspin}{(W_{\i\j}^{\beta})^{\trans}}
      \end{scope}
    }
  }
  \draw[rule] (0,4.05) -- (15.4,4.05);
  \node[heading] at (0,4.57) {(b) \quad Second SVD across groups};
  \node[note] at (15.4,4.57) {Rows aligned by parity mask};
  \foreach \y/\axiscolor/\spin/\mask/\idx/\idA/\idB/\coord in
    {5.82/aspin/\alpha/x/i/i1/i2/A,7.54/bspin/\beta/y/j/1j/2j/B}{
    \begin{scope}[shift={(0,\y)}]
      \node[anchor=west,text=\axiscolor!85!black] at (.25,0)
        {Fixed $\spin$ flip $\mask_{\idx}$};
      \svdbracket{3.6}{6.49}{-.80}{.80}
      \svdblock{4.40}{0}{1.15}{1.42}{\axiscolor}{W_{\idA}^{\spin}}
      \svdblock{5.69}{0}{1.15}{1.42}{\axiscolor}{W_{\idB}^{\spin}}
      \draw[flow] (6.99,0) -- (8.85,0) node[midway,above=3pt,font=\sffamily\footnotesize] {SVD};
      \svdblock{9.99}{0}{1.15}{1.42}{\axiscolor}{Q_{\idx}^{\spin}}
      \node at (11,0) {$\cdot$};
      \svdbracket{11.42}{14.91}{-.51}{.51}
      \svdblock{12.33}{0}{1.52}{.85}{\axiscolor}{\mathbf{\coord}_{\idA}}
      \svdblock{14}{0}{1.52}{.85}{\axiscolor}{\mathbf{\coord}_{\idB}}
    \end{scope}
  }
  \draw[rule] (0,8.72) -- (15.4,8.72);
  \node[heading] at (0,9.24) {(c) \quad Shared bases and group-specific couplings};
  \node[note] at (15.4,9.24) {$T_{ij}=\mathbf{A}_{ij}\mathbf{B}_{ij}^{\trans}$};
  \begin{scope}[shift={(0,11.34)}]
    \svdbracket{.04}{3.84}{-1.58}{1.58}
    \svdbracket{4.96}{7.66}{-1.58}{1.58}
    \svdbracket{8.23}{10.93}{-1.07}{1.07}
    \svdbracket{11.5}{15.3}{-1.07}{1.07}
    \node at (4.40,0) {$=$};
    \foreach \i/\u in {1/-1,2/1}{
      \foreach \j/\v in {1/-1,2/1}{
        \svdblock{1.94+.89*\v}{.76*\u}{1.68}{1.42}{ink}{M_{\i\j}}
        \svdblock{9.58+.62*\v}{.5*\u}{1.13}{.87}{core}{T_{\i\j}}
      }
      \svdblock{6.31+.62*\u}{.76*\u}{1.13}{1.42}{aspin}{Q_{\i}^{\alpha}}
      \node[ink!70] at (6.31-.62*\u,.76*\u) {$0$};
      \svdblock{13.4+.89*\u}{.5*\u}{1.68}{.87}{bspin}{(Q_{\i}^{\beta})^{\trans}}
      \node[ink!70] at (13.4-.89*\u,.5*\u) {$0$};
    }
  \end{scope}
\end{tikzpicture}
  \caption{Two-layer factorization of four mixed-spin groups. (a) The first SVD factors each $M_{ij}=M_{g_{ij}}$ independently into $W_{ij}^\alpha=W_{g_{ij}\alpha}$ and $W_{ij}^\beta=W_{g_{ij}\beta}$, with the latter transposed in the product. (b) The second SVD gives one basis per row ($Q_i^\alpha=Q_{c_i}^\alpha$, blue) and per column ($Q_j^\beta=Q_{c'_j}^\beta$, orange). The blocks $\mathbf{A}_{ij}$ and $\mathbf{B}_{ij}$ contain the coordinates in these bases. (c) Each group is recovered as $M_{ij}=Q_i^\alpha T_{ij}(Q_j^\beta)^{\trans}$. Block sizes are schematic.}
  \label{fig:sharing}
\end{figure}

We use a two-layer singular value decomposition (SVD2) to separate the spin dependence within each group and then identify common factors across groups. Figure~\ref{fig:sharing} follows four groups $g_{ij}=(x_i,y_j)$ with nonzero flips on both spin axes through the two layers. Here $i$ and $j$ index the $\alpha$ and $\beta$ flip masks, respectively.

The first layer uses the groupwise factorization introduced in Ref.~\cite{LiPauli}. For $r_g=\operatorname{rank}M_g$, the compact SVD gives
\begin{equation}
 M_g=U_g\Sigma_gV_g^\dagger
     =W_{g\alpha}W_{g\beta}^{\trans},
 \qquad
 \begin{cases}
 W_{g\alpha}=U_g\sqrt{\Sigma_g},\\
 W_{g\beta}=\overline{V_g}\sqrt{\Sigma_g}.
 \end{cases}
 \label{eq:group-factors}
\end{equation}
Each factor has $r_g$ columns, corresponding to the nonzero singular values of $M_g$. The complex conjugation in $W_{g\beta}$ accounts for the ordinary transpose in the product. This first-layer factorization, referred to as SVD1 when used alone, expresses the group contribution through products of single-spin functions. A function evaluated on one spin string can then be reused over compatible strings of the other spin within that group.

The second layer extends this reuse across groups. Groups with the same flip on one spin axis act on the same single-spin transitions, but their first-layer factors are obtained independently and may contain common directions. To organize these factors, we classify groups as diagonal, pure $\alpha$, pure $\beta$, or mixed according to whether $p_g$ and $q_g$ are zero. The diagonal group $g=0$ is treated separately. For each remaining group, let $\kappa_g$ denote its type and define the single-spin label $c_\sigma=(x_{g\sigma},\kappa_g)$, with $x_{g\alpha}=p_g$ and $x_{g\beta}=q_g$. Keeping the excitation types separate allows each type to use its own shared space.

For each label $c$, align the factor rows on the union $Z_c^\sigma$ of their parity masks, filling missing rows with zeros. We likewise extend each $M_g$ by zeros on both axes to $Z_{c_\alpha}^\alpha\times Z_{c_\beta}^\beta$. With this indexing, concatenate the factors to form
\begin{equation}
 \mathcal W_c^\sigma=
 [\,W_{g_1\sigma}\;\cdots\;W_{g_k\sigma}\,].
 \label{eq:shared-factor-matrix}
\end{equation}
The second-layer SVD gives
\begin{equation}
 \begin{aligned}
 \mathcal W_c^\sigma
 &=Q_c^\sigma\Lambda_c^\sigma(R_c^\sigma)^\dagger,\\
 d_c^\sigma&=\operatorname{rank}\mathcal W_c^\sigma,
 \qquad
 (Q_c^\sigma)^\dagger Q_c^\sigma=I_{d_c^\sigma}.
 \end{aligned}
 \label{eq:common-span}
\end{equation}
Here $\Lambda_c^\sigma$ contains all nonzero singular values, and the columns of $Q_c^\sigma$ form an orthonormal basis spanning the factors of every group with label $c$. This common-basis construction is related to the factor spaces used in multilinear SVD and Tucker decompositions~\cite{DeLathauwer2000,KoldaBader2009}. To see why $d_c^\sigma$ is minimal, let $M_{g,\alpha}=M_g$ and $M_{g,\beta}=M_g^{\trans}$, with rows aligned on $Z_c^\sigma$. The partner factor in Eq.~\eqref{eq:group-factors} has full column rank, so $M_{g,\sigma}$ and $W_{g\sigma}$ have the same column space. Thus
\begin{equation}
 d_c^\sigma=\operatorname{rank}
   [\,M_{g_1,\sigma}\;\cdots\;M_{g_k,\sigma}\,].
 \label{eq:minimal-span}
\end{equation}
Every common basis that reconstructs these matrices must span this space, and $Q_c^\sigma$ attains the minimum. For example, two rank-one groups with factors $(1,0)^{\trans}$ and $(0,1)^{\trans}$ on the same axis require two shared components. This minimum applies in the Pauli coefficient space. Evaluating the functions at fixed electron number can introduce further dependencies, such as $\sum_i n_{i\sigma}=m_\sigma I$ with $n_{i\sigma}=a^\dagger_{i\sigma}a_{i\sigma}$.

The two layers are connected by expressing each group factor in the corresponding shared basis. For a given group $g$, write $Q_\sigma=Q_{c_\sigma}^\sigma$ and define
\begin{equation}
 \mathbf{A}_g=Q_\alpha^\dagger W_{g\alpha},
 \qquad
 \mathbf{B}_g=Q_\beta^\dagger W_{g\beta},
 \qquad
 T_g=\mathbf{A}_g\mathbf{B}_g^{\trans}.
 \label{eq:core}
\end{equation}
The complete two-layer representation is then
\begin{equation}
 M_g=Q_\alpha T_gQ_\beta^{\trans}.
 \label{eq:reconstruct}
\end{equation}
For each group, the $d_{c_\alpha}^\alpha\times d_{c_\beta}^\beta$ coupling matrix $T_g$ links the two shared bases. Since $Q_\sigma Q_\sigma^\dagger W_{g\sigma}=W_{g\sigma}$, substitution into Eq.~\eqref{eq:group-factors} recovers every coefficient of $M_g$ exactly.

In Figure~\ref{fig:sharing}a, the groups in row $i$ have the same $\alpha$ label $c_i=(x_i,\mathrm{mixed})$ and those in column $j$ have the same $\beta$ label $c'_j=(y_j,\mathrm{mixed})$. For each label, we concatenate the untransposed factors horizontally. Equation~\eqref{eq:common-span} gives the coordinate blocks shown in panel~b,
\[
 [\,\mathbf{A}_{i1}\ \mathbf{A}_{i2}\,]=\Lambda_{c_i}^\alpha(R_{c_i}^\alpha)^\dagger,\qquad
 [\,\mathbf{B}_{1j}\ \mathbf{B}_{2j}\,]=\Lambda_{c'_j}^\beta(R_{c'_j}^\beta)^\dagger.
\]
Panel~c shows how the bases are reused. For example, $M_{11}$ shares $Q_1^\alpha$ with $M_{12}$ and $Q_1^\beta$ with $M_{21}$, while retaining its own coupling $T_{11}$.

The shared representation also satisfies
\begin{equation}
 \begin{aligned}
 T_g&=Q_\alpha^\dagger M_g\overline{Q_\beta},
 \qquad
 \operatorname{rank}T_g=\operatorname{rank}M_g=r_g,\\
 \max_{g:\,c_\sigma=c}r_g
 &\leq d_c^\sigma
 \leq
 \min\!\left(
 |Z_c^\sigma|,
 \sum_{g:\,c_\sigma=c}r_g
 \right).
 \end{aligned}
 \label{eq:rank-core}
\end{equation}
These bounds follow because the shared space contains every group factor space and cannot exceed either the number of parity masks or the total number of factor columns. SVD2 therefore combines groupwise spin separation with cross-group sharing while preserving the rank and contribution of each group when all nonzero directions are retained. The resulting shared functions can be evaluated once on the allowed single-spin transitions and reused by all partner groups.

\subsection{Contraction of shared factors on multicore CPUs}
\label{sec:hv-contractions}
We arrange the CI coefficients in symmetry blocks with $\alpha$ strings as rows and $\beta$ strings as columns. For a source occupation string $s$, define the parity vector and the shared single-spin function as
\begin{equation}
 \chi_c(s)_z=(-1)^{z\cdot s},
 \qquad
 \phi_c^\sigma(s)=(Q_c^\sigma)^{\trans}\chi_c(s),
 \qquad z\in Z_c^\sigma.
 \label{eq:shared-phase}
\end{equation}
For a nondiagonal group $g$, the amplitude connecting the source $(a,b)$ to $(a\oplus p_g,b\oplus q_g)$ is
\begin{equation}
 K_g(a,b)
 =\chi_{c_\alpha}(a)^{\trans}M_g\chi_{c_\beta}(b)
 =\phi_{c_\alpha}^\alpha(a)^{\trans}
 T_g\phi_{c_\beta}^\beta(b).
 \label{eq:edge-amplitude}
\end{equation}
The second equality follows from Eq.~\eqref{eq:reconstruct} and holds for both real and complex coefficients. The single-spin labels on $\phi^\sigma$ are omitted below when they are fixed by the group.

For the diagonal group, the first-layer factors give
\begin{equation}
 F_{0r}^\sigma(s)=\sum_z W_{0\sigma}[z,r](-1)^{z\cdot s},
 \qquad
 D(a,b)=\sum_{r=1}^{r_0}F_{0r}^\alpha(a)F_{0r}^\beta(b).
 \label{eq:diagonal-amplitude}
\end{equation}
For a target determinant $(a_t,b_t)\in\Omega$, group $g$ determines the source $(a_g,b_g)=(a_t\oplus p_g,b_t\oplus q_g)$. The complete Hamiltonian--vector product is therefore
\begin{equation}
 y_{a_t,b_t}
 =D(a_t,b_t)v_{a_t,b_t}
 +\sum_{\substack{g\ne0\\(a_g,b_g)\in\Omega}}
 K_g(a_g,b_g)v_{a_g,b_g}.
 \label{eq:hv}
\end{equation}
Only source determinants in $\Omega$ contribute, so this expression evaluates $y=P_\Omega HP_\Omega v$ for an arbitrary CI vector in the chosen space.

For a mixed group, fixing the target $\alpha$ row also fixes the source row $a_g$. The vector $u_g(a_g)=T_g^{\trans}\phi^\alpha(a_g)$ can then be reused over all compatible $\beta$ transitions. Each contributes $u_g(a_g)^{\trans}\phi^\beta(b_g)v_{a_g,b_g}$ to the output.

For a pure $\alpha$ group, the $\beta$ string is unchanged, but its occupations can still affect the transition amplitude. For example, $a^\dagger_{i\alpha}a_{j\alpha}n_{k\beta}$ contributes only when orbital $k$ is occupied on the $\beta$ axis. The dependence on this spectator string enters through $T_g\phi^\beta(b)$. For a pure $\beta$ group, the corresponding factor is $T_g^{\trans}\phi^\alpha(a)$.

For the stand-alone comparisons with PySCF, BinSim performed both SVDs in Figure~\ref{fig:sharing} offline and tabulated the transition indices and weights. Each product used these tables for the pure- and mixed-spin contributions and included the diagonal term once (Section~S7 of the Supporting Information).

\subsection{Analysis of computational cost}
\label{sec:hv-ranks}

The structure of the electronic Hamiltonian bounds the dimensions of the shared factors. For real spatial orbitals, the integral symmetries $(ij|kl)=(ji|kl)=(ij|lk)$ give
\begin{equation}
H_{\mathrm{mixed}}=\sum_{i<j,\,k<l}(ij|kl)\,\tau^\alpha_{ij}\otimes\tau^\beta_{kl},
\qquad
\tau^\sigma_{ij}=a^\dagger_{i\sigma}a_{j\sigma}+a^\dagger_{j\sigma}a_{i\sigma}.
\label{eq:hopping}
\end{equation}
All mixed groups with the same flip on one spin axis therefore share the same hopping operator on that axis. Each nonzero mixed group has rank one, and one shared component suffices for every nonempty mixed single-spin label, $d_c^\sigma=1$. Thus, at most $\binom{n}{2}$ shared directions per axis represent up to $\binom{n}{2}^{2}$ mixed couplings.

For $i<j$ the amplitude of $\tau_{ij}$ on a source string $s$ is
\begin{equation}
 f_{ij}(s)=\mathbf{1}_{s_i\ne s_j}\,(-1)^{\sum_{i<l<j}s_l}.
 \label{eq:hop-sign}
\end{equation}
The endpoint occupations determine whether the transition is allowed, and the intervening occupations determine its sign. For four nonzero mixed groups in real orbitals, the eight column vectors in Figure~\ref{fig:sharing}a reduce to four shared basis vectors and four scalar couplings $T_{ij}$ in panel~c. Section~S1 of the Supporting Information derives these scalars and evaluates all four contributions for a three-orbital example.

Pure two-orbital flip groups have rank at most two, while nonzero pure four-orbital flip groups have rank one. Their spectator-spin factors lie in $\operatorname{span}\{I,n_{1\sigma},\ldots,n_{n\sigma}\}$, giving a shared spectator dimension at most $n+1$. For the diagonal group, the direct Coulomb matrix $\mathcal J_{ij}=(ii|jj)$ gives
\begin{equation}
r_0=\operatorname{rank}M_0\leq\operatorname{rank}\mathcal J+2\leq n+2.
\label{eq:diagonal-rank}
\end{equation}
These dimensions refer to the Pauli coefficient spaces before evaluation in a determinant sector. For complex orbitals, the two hopping orientations can have independent couplings. Mixed group ranks and shared mixed dimensions are at most two, and pure two-orbital group ranks are at most three. The diagonal bound remains valid.

Let $E_x^\sigma$ count the particle-number-preserving transitions for flip $x$ on spin axis $\sigma$, and let $d_{g\sigma}=d_{c_\sigma}^\sigma$ be the shared dimension for group $g$ on that axis. The numbers of entries in the full phase tables, coupling matrices, and diagonal factors are
\begin{equation}
\begin{aligned}
M_\Phi&=\sum_{\sigma,\,c=(x,\kappa)}E_x^\sigma d_c^\sigma,
&
M_T&=\sum_{g\ne0}d_{g\alpha}d_{g\beta},\\
M_D&=(|\mathcal S_\alpha|+|\mathcal S_\beta|)r_0.
\end{aligned}
\label{eq:storage}
\end{equation}
Equation~\eqref{eq:storage} counts the scalar entries of the expanded representation. The CPU implementation can combine factors during preparation and reuse workspace across stages. Its process memory also includes the CI vectors, transition indices, and thread-local buffers. Sections~S1 and S2 of the Supporting Information derive the rank bounds for real and complex orbitals. Sections~S3 and S4 give the transition rules, storage bounds, and operation counts.

\begingroup
\clubpenalty=10000
\widowpenalty=10000
\section{Results}
\label{sec:results}

\subsection{Computational details}
\label{sec:methods}

We used real double precision and canonical restricted Hartree--Fock starting orbitals. The stand-alone benchmarks retained all electrons and orbitals and used the totally symmetric determinant sector. Each pair of calculations used identical integrals and scalar offsets.

BinSim applied a $10^{-12}$~Ha threshold to the Jordan--Wigner mapping and first SVD (Sections~S5 and S6). The reference was the standard symmetry-adapted FCI contraction in PySCF~2.8.0~\cite{Sun2018,Sun2020}.

We timed BinSim and PySCF at equal thread counts on separate dual-socket AMD EPYC 9755 nodes using single-threaded OpenBLAS. We averaged the wall times of three products after one warmup, excluding preparation and normalization. Peak resident set size (RSS) included preparation. Section~S7 details input updates and output allocation.

\subsection{Accuracy of BinSim}
\label{sec:svd2-accuracy}

For each molecule in Table~\ref{tab:single-cpu}, BinSim and PySCF used the same normalized random CI vector $v$ (Section~S6). Let $v_{\rm BinSim}$ and $v_{\rm PySCF}$ denote their respective outputs $y$ in Eq.~\eqref{eq:hv}. The two-norm of their difference was below $10^{-12}$~Ha in all five cases (Table~\ref{tab:accuracy}).

\begin{table}[htbp]
  \centering
  \caption{Differences between complete Hamiltonian--vector products for one real random input per molecule. Sector gives the computational point group and the selected irreducible representation.}
  \label{tab:accuracy}
  \small
  \begin{tabular}{@{}lcr@{}}
  \toprule
  System & Sector & $\|v_{\rm BinSim}-v_{\rm PySCF}\|_2$ (Ha) \\
  \midrule
  $\mathrm{CH_{3}OOH}$ & $C_{1}(A)$ & $2.742\times10^{-13}$ \\
  $\mathrm{CH_{3}CN}$ & $C_{s}(A')$ & $6.039\times10^{-13}$ \\
  $\mathrm{CH_{4}}$ & $D_{2}(A)$ & $3.482\times10^{-14}$ \\
  $\mathrm{H_{2}O}$ & $C_{2v}(A_1)$ & $6.431\times10^{-14}$ \\
  $\mathrm{O_{2}}$ & $D_{2h}(A_g)$ & $2.802\times10^{-13}$ \\
  \bottomrule
  \end{tabular}
\end{table}

\subsection{Storage requirements}
\label{sec:svd2-structure}
For $\mathrm{N}_2$ at 1.10~\AA, we retained all electrons and orbitals in each of four basis sets~\cite{Hehre1969,Hehre1972,Dunning1989}. We selected the $A_g$ sector of $D_{2h}$ with $(m_\alpha,m_\beta)=(7,7)$. We evaluated Eq.~\eqref{eq:storage} combinatorially over the full single-spin spaces, counting one identity transition per spectator string and label. This avoided allocating the expanded tables or CI vectors for the larger bases.

\begin{table}[htbp]
  \centering\small
  \caption{Expanded factor tables for $\mathrm{N}_2$ in the $A_g$ sector. $D_{A_g}$ is the CI dimension. The three phase columns sum to $M_\Phi$ over both spins, and $M_T$ counts nondiagonal coupling entries. Ratio is the number of independently tabulated nondiagonal phase entries divided by $M_\Phi$, computed before rounding.}
  \label{tab:structure}
  \setlength{\tabcolsep}{3pt}
  \begin{tabular}{@{}lrrrrrr@{}}
  \toprule
  & & \multicolumn{3}{c}{Shared phase entries} & & \\
  \cmidrule(lr){3-5}
  Basis & $D_{A_g}$ & Mixed & Pure moving & Pure spectator & $M_T$ & Ratio \\
  \midrule
  STO-3G & $1.82\times10^{3}$ & $5.04\times10^{3}$ & $3.36\times10^{3}$ & $1.68\times10^{3}$ & $8.69\times10^{2}$ & 4.72 \\
  6-31G & $1.27\times10^{8}$ & $4.90\times10^{6}$ & $1.14\times10^{7}$ & $1.08\times10^{6}$ & $1.90\times10^{4}$ & 8.58 \\
  cc-pVDZ & $1.75\times10^{11}$ & $3.48\times10^{8}$ & $1.31\times10^{9}$ & $6.39\times10^{7}$ & $1.51\times10^{5}$ & 13.23 \\
  cc-pVTZ & $1.86\times10^{16}$ & $2.87\times10^{11}$ & $2.47\times10^{12}$ & $4.56\times10^{10}$ & $6.53\times10^{6}$ & 34.57 \\
  \bottomrule
  \end{tabular}
\end{table}

The ratio of independent to shared phase counts increased with basis size (Tables~\ref{tab:structure} and S1). In 6-31G, for example, 3393 mixed groups used just 153 distinct orbital pairs per spin axis (Section~S4). In all four bases, every orbital pair occurred and required only one mixed-spin factor per axis. The mixed phase count therefore equals the number of allowed single-electron transitions summed over both axes, $2\binom{n}{7}\,7(n-7)$.

\begin{samepage}
Only spectator factors are shared across pure groups. The moving-spin ranks reached the bounds for both two- and four-orbital flips. In cc-pVTZ, moving-spin factors accounted for $88.1\%$ of $M_\Phi$, predominantly from four-orbital flips.\par
\end{samepage}

The CI dimension grew faster than the phase count. The ratio $M_\Phi/D_{A_g}$ fell from 5.53 in STO-3G to $1.50\times10^{-4}$ in cc-pVTZ. For this series, the fraction of determinants in the totally symmetric sector of $D_{2h}$ satisfies $f_{A_g}=D_{A_g}/\binom{n}{7}^{2}\geq1/8$. The bounds in Section~S4 then give $M_\Phi/D_{A_g}=O(n^{-5})$ and $M_T/D_{A_g}=O(n^{-9})$. Even so, fully tabulating the cc-pVTZ phases in double precision would require 20.35~TiB. Evaluating groups in batches can limit peak storage by recomputing phases~\cite{LiPauli}.

\subsection{Strong scaling for \texorpdfstring{$\mathrm{N}_2$}{N2}/6-31G}
\label{sec:scaling}

In the same $A_g$ sector, BinSim was faster than PySCF at every thread count tested (Figure~\ref{fig:cpu-scaling}). At high thread counts, the gap widened as the mean time per product continued to fall for BinSim and generally rose for PySCF.

\begin{figure}[!htb]
  \centering
  \includegraphics[width=\linewidth]{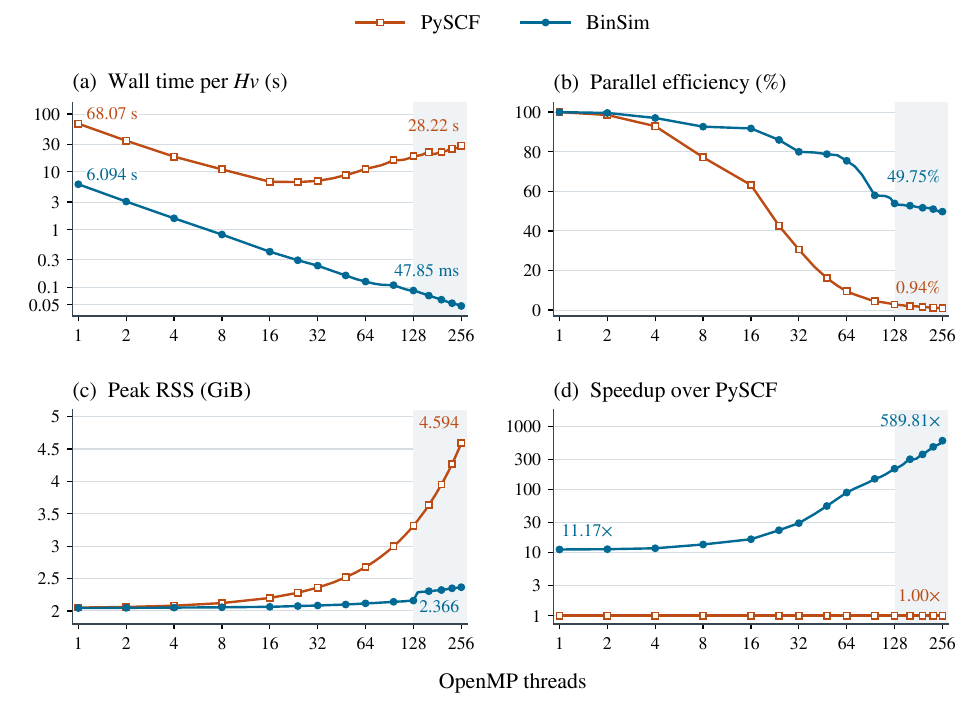}
  \caption{Strong scaling of the $\mathrm{N}_2$/6-31G Hamiltonian--vector product on AMD EPYC 9755. (a) Mean wall time $T_X(p)$ for program $X$ on $p$ threads. (b) Parallel efficiency $T_X(1)/[pT_X(p)]$. (c) Peak process RSS. (d) Speedup $T_{\rm PySCF}(p)/T_{\rm BinSim}(p)$ at equal thread counts. Curves show all 35 thread counts, with markers at selected points. Labels in (a) and (d) give the times and speedups at 1 and 256 threads. Shading indicates use of both sockets.}
  \label{fig:cpu-scaling}
\end{figure}

Using both sockets gave BinSim a 1.85-fold speedup over one full socket. At 256 threads, setup with the precompiled Hamiltonian took about as long as nine products.

\begin{samepage}
Peak RSS was similar on one thread. At 256 threads, BinSim used 51.5\% of the PySCF peak. PySCF allocates link tables and accumulation buffers per thread. BinSim reuses workspace across stages and replicates selected tables on the second socket (Section~S7).\par
\end{samepage}

\subsection{Product times across molecular systems}
\label{sec:sectors}

BinSim was faster on one thread for all five additional molecules (Table~\ref{tab:single-cpu}), including methyl hydroperoxide, where $C_1$ symmetry leaves the full fixed-spin space intact. The speedup was smaller for $\mathrm{O}_2$ than for $\mathrm{N}_2$ despite the same basis set and $A_g$ symmetry. Electron counts and CI dimensions vary across the series, so the comparison does not isolate the effect of symmetry.

\begin{table}[htbp]
  \centering
  \caption{Mean single-thread wall time per Hamiltonian--vector product on AMD EPYC 9755, rounded to the nearest second. The sector column gives the computational point group and its totally symmetric irreducible representation. Speedup is the ratio of unrounded PySCF and BinSim times.}
  \label{tab:single-cpu}
  \small
  \setlength{\tabcolsep}{4pt}
  \begin{tabular}{@{}llcrrrr@{}}
    \toprule
    System & Basis & Sector & CI dimension & PySCF & BinSim & Speedup \\
    \midrule
    $\mathrm{CH_{3}OOH}$ & STO-3G & $C_{1}(A)$ & $7.36\times10^{8}$ & 1244 & 274 & $4.54\times$ \\
    $\mathrm{CH_{3}CN}$ & STO-3G & $C_{s}(A')$ & $5.06\times10^{8}$ & 468 & 78 & $5.98\times$ \\
    $\mathrm{CH_{4}}$ & 6-31G(d) & $D_{2}(A)$ & $1.73\times10^{8}$ & 166 & 19 & $8.55\times$ \\
    $\mathrm{H_{2}O}$ & cc-pVDZ & $C_{2v}(A_1)$ & $4.52\times10^{8}$ & 606 & 67 & $9.10\times$ \\
    $\mathrm{O_{2}}$ & 6-31G & $D_{2h}(A_g)$ & $2.39\times10^{8}$ & 134 & 16 & $8.41\times$ \\
    \bottomrule
  \end{tabular}
\end{table}

SVD2 evaluated the complete Hamiltonian--vector product $1.99$--$10.39\times$ faster than SVD1 across the seven molecules in Table~S3.

\subsection{CASSCF calculations}
\label{sec:casscf}

To assess how faster products affect orbital optimization, we targeted the lowest $A_g$ root of $\mathrm{Cr}_2$/cc-pVDZ~\cite{Balabanov2005,Balabanov2006} at 1.68~\AA{} in $D_{2h}$ symmetry. The comparison used six active electrons of each spin in 20 orbitals. In a common one-step CASSCF driver based on PySCF~\cite{Sun2017CASSCF,Sun2020}, we varied only the $Hv$ routine used in the Davidson solver and the CI response calculation.

Symmetry-preserving rotations leave the allowed transitions unchanged. BinSim built the transition tables once and updated the weights directly from the transformed integrals, using the analytic hopping signs in Eq.~\eqref{eq:hop-sign} for mixed excitations. Orbital optimization therefore required no explicit Pauli expansion or numerical SVD (Section~S8).

\begin{table}[htbp]
  \centering
  \caption{CASSCF optimizations of $\mathrm{Cr}_2$/cc-pVDZ on 256 AMD EPYC 9755 cores. Each configuration ran once on a separate node of the same model. Product times include setup and weight updates. Total times cover the initial integral transformation through finalization, excluding Hartree--Fock and the final residual check. Time outside $Hv$ equals total time minus cumulative $Hv$ time. Differences and speedups use unrounded times.}
  \label{tab:cr2}
  \small
  \setlength{\tabcolsep}{4pt}
  \begin{tabular}{@{}lrrrr@{}}
  \toprule
  & \multicolumn{3}{c}{CAS(12e,20o)} & \multicolumn{1}{c}{CAS(12e,24o)} \\
  \cmidrule(lr){2-4}\cmidrule(l){5-5}
  Quantity & PySCF & BinSim & Speedup & BinSim \\
  \midrule
  Macroiterations & 15 & 15 & --- & 9 \\
  Microiterations & 55 & 55 & --- & 32 \\
  $Hv$ calls in Davidson & 905 & 904 & --- & 613 \\
  $Hv$ calls in CI response & 168 & 168 & --- & 100 \\
  Mean time per $Hv$ (s) & 40 & 0.20 & $197.85\times$ & 3.74 \\
  Cumulative $Hv$ time (s) & 42829 & 216 & $198.04\times$ & 2667 \\
  Time outside $Hv$ (s) & 194 & 120 & --- & 1004 \\
  CASSCF time (s) & 43023 & 336 & $128.12\times$ & 3671 \\
  Peak RSS (GiB) & 64.24 & 61.27 & --- & 644.36 \\
  CI residual norm ($10^{-8}$ Ha) & 9.23 & 9.06 & --- & 9.86 \\
  \bottomrule
  \end{tabular}
\end{table}

The 20-orbital runs followed nearly identical convergence trajectories (Figure~S1). They differed by one $Hv$ call (Table~\ref{tab:cr2}) and by $1.67\times10^{-10}$~Ha in final energy.

Replacing the PySCF contraction with BinSim reduced the fraction of time spent in $Hv$ from 99.55\% to 64.40\%. The time spent on subspace operations, density matrix construction, and orbital updates limited the speedup of the full optimization.

\begin{samepage}
Extending the active space to 24 orbitals increased the $A_g$ dimension to $2.26\times10^9$, beyond the signed 32-bit index range of the PySCF contraction used here. BinSim completed the optimization using 64-bit vector lengths. Its native routines for table construction and weight updates accounted for 4.65\% of cumulative product time with 20 orbitals and 0.20\% with 24 (Section~S8).\par
\end{samepage}

\begin{samepage}
For the chosen starting orbitals, the larger active space lowered the converged energy by 26.75~mHa, from $-2086.729352324$ to $-2086.756099595$~Ha. All three optimizations gave $\langle S^2\rangle<2\times10^{-13}$ in units of $\hbar^2$, consistent with singlet states.\par
\end{samepage}

\section{Conclusions}

The first SVD separates the $\alpha$ and $\beta$ spin-string factors within each excitation group. The second SVD identifies a common basis across groups with the same flip and excitation type on one spin axis. Its minimum dimension is the joint rank of the corresponding factors in Pauli coefficient space. For mixed-spin double excitations, one factor per orbital pair and spin suffices in real spatial orbitals. Complex orbitals can require two because the hopping directions can carry independent weights.

For $\mathrm{N}_2$, sharing reduced the storage of mixed-spin and spectator factors. As the basis grew, the moving-spin factors of pure excitations came to dominate the phase tables. The CI vector still contains every amplitude in the chosen sector, and the determinant connectivity is unchanged.

BinSim outperformed PySCF on one thread for all six molecules and at every thread count tested for $\mathrm{N}_2$. In the $\mathrm{Cr}_2$ CASSCF calculations, symmetry-preserving orbital rotations allowed BinSim to reuse the same transition tables. Updating the integral-dependent weights took only a small fraction of the product time, so much of the speedup carried over to the full optimization.

\endgroup

\clearpage
\section*{Data and Software Availability}
The ancillary files contain molecular inputs, norms of product differences, group counts, timings, peak memory measurements, and $\mathrm{Cr}_2$ convergence histories. Python scripts reproduce the tables and both data plots from these records. The README gives the file formats and commands. The package excludes the BinSim solver and contraction kernels. PySCF is available from the \href{https://pypi.org/project/pyscf/}{Python Package Index}.

\section*{Supporting Information}
Spin-string rank derivations, storage and work estimates, numerical protocols, comparisons of SVD1 and SVD2, additional CPU benchmarks, and $\mathrm{Cr}_2$ convergence plots (PDF). Molecular specifications and solver settings (JSON), numerical checks, timings and convergence data (CSV), and scripts for regenerating the tables and plots (Python).

\section*{Acknowledgments}
This work was supported by the National Natural Science Foundation of China (22422304, 22393913) and the robotic AI-Scientist platform of the Chinese Academy of Sciences.

\section*{Conflict of Interest}
The authors declare no competing financial interests.

\clearpage
\begingroup
\raggedright
\bibliography{references}
\endgroup
\end{document}


\section{Structural ranks for real orbitals}
\label{sec:hv-ranks}
In chemists' notation, the Hamiltonian for $n$ spatial orbitals with scalar offset $E_0$ is
\begin{equation}
 H=E_0 I+\sum_{ij\sigma}h_{ij}a^\dagger_{i\sigma}a_{j\sigma}
 +\tfrac12\sum_{ijkl\sigma\sigma'}(ij|kl)
 a^\dagger_{i\sigma}a^\dagger_{k\sigma'}a_{l\sigma'}a_{j\sigma}.
 \label{eq:electronic}
\end{equation}
With all $\alpha$ orbitals preceding the $\beta$ orbitals in the Jordan--Wigner mapping, terms with joint flip $g=(p_g,q_g)$ form the group
\begin{equation}
 H_g=\sum_{z,w}M_g[z,w]\,X^{p_g}Z^z\otimes X^{q_g}Z^w .
 \label{eq:pauli-slice}
\end{equation}
Here $z,w$ are parity masks and $r_g=\operatorname{rank}M_g$. For nondiagonal groups, $c=(x,\kappa)$ specifies a single-spin flip $x$ and the group type $\kappa$ (pure $\alpha$, pure $\beta$, or mixed). The shared dimension $d_c^\sigma$ is the joint rank of the factors on axis $\sigma$ after aligning their parity masks. We derive the structural ranks in the full Pauli coefficient space.

Write $E^\sigma_{ij}=a^\dagger_{i\sigma}a_{j\sigma}$. Moving $a_{j\alpha}$ past the two $\beta$ operators in Eq.~\eqref{eq:electronic} preserves the sign, and the two equivalent spin orderings cancel the factor $1/2$. The opposite-spin part is thus $\sum_{ijkl}(ij|kl)E_{ij}^\alpha\otimes E_{kl}^\beta$. For real orbitals, the symmetries $(ij|kl)=(ji|kl)=(ij|lk)$ let us combine the four hopping orientations for $i<j$, $k<l$ as
\begin{equation}
 H_{\mathrm{mixed}}=\sum_{i<j,\,k<l} J_{ij,kl}\,
 \tau^\alpha_{ij}\otimes\tau^\beta_{kl}
 \;\Longrightarrow\;
 \begin{cases}
  J_{ij,kl}=(ij|kl),\\
  \tau^\sigma_{ij}=E^\sigma_{ij}+E^\sigma_{ji}.
 \end{cases}
 \label{eq:hopping}
\end{equation}
Let $e_i$ denote the $i$th unit mask, $x=e_i\oplus e_j$, and $z$ the mask of orbitals strictly between $i$ and $j$. On either spin axis the hopping operator and its amplitude on a source string $s$ are
\begin{equation}
 \tau_{ij}=\tfrac12 X^x Z^z (I-Z^x),\qquad
 f_{ij}(s)=\tfrac12(-1)^{z\cdot s}\big[1-(-1)^{s_i+s_j}\big].
 \label{eq:hopping-phase}
\end{equation}
Let $u_{ij}$ have coefficients $+1/2$ at $z$ and $-1/2$ at $z\oplus x$. The mixed block $M_g=J_{ij,kl}u_{ij}u_{kl}^{\trans}$ has four coefficients of magnitude $|J_{ij,kl}|/4$. Since $\|u_{ij}\|_2=\|u_{kl}\|_2=1/\sqrt{2}$, the block has rank one with singular value $|J_{ij,kl}|/2$ for $J_{ij,kl}\ne0$. The flip fixes the unordered pair and hence the direction $u_{ij}$ for every partner, giving $d_c^\sigma=1$ for each nonempty mixed label.

\paragraph{The four groups in Figure~1 of the main text.}
Let $x_i,y_j$ index the $\alpha$ and $\beta$ orbital pairs in Figure~1. For each nonzero coupling, the first SVD gives $W_{ij}^\alpha\propto u_{x_i}$ and $W_{ij}^\beta\propto u_{y_j}$. Each concatenation in panel~b therefore has rank one. Choosing the basis signs as in Eq.~\eqref{eq:hopping-phase} gives
\[
 Q_i^\alpha=\sqrt{2}\,u_{x_i},\qquad
 Q_j^\beta=\sqrt{2}\,u_{y_j},\qquad
 T_{ij}=\tfrac12 J_{x_i,y_j}.
\]
Each block in panel~c then satisfies $Q_i^\alpha T_{ij}(Q_j^\beta)^{\trans}=J_{x_i,y_j}u_{x_i}u_{y_j}^{\trans}=M_{ij}$.

For a three-orbital example, choose the flip masks with endpoints
\[
 x_1=\{1,3\},\quad x_2=\{2,3\},\qquad
 y_1=\{1,2\},\quad y_2=\{2,3\}.
\]
From $a=\{1,2\}$, the $\alpha$ targets are $\{2,3\}$ and $\{1,3\}$. Only the first hop crosses an occupied orbital, giving signs $(-1,+1)$. From $b=\{2\}$, the adjacent $\beta$ hops reach $\{1\}$ and $\{3\}$ with positive signs. Using the amplitudes in Eq.~\eqref{eq:edge-amplitude}, we obtain
\[
 \left[K_{g_{ij}}(a,b)v_{a,b}\right]_{i,j=1}^{2}
 =v_{a,b}\begin{pmatrix}
 -J_{13,12}&-J_{13,23}\\
  J_{23,12}& J_{23,23}
 \end{pmatrix}.
\]

\paragraph{Pure-spin and diagonal groups.}
For a pure $\alpha$ flip of $i,j$, collect the one-body and same-spin terms with this mask in $A_{ij}^\alpha$. The opposite-spin terms leave the $\beta$ string unchanged, giving
\begin{equation}
 H_g=A_{ij}^\alpha\otimes I+\tau_{ij}^\alpha\otimes B_{ij}^\beta
 \;\Longrightarrow\;
 \begin{cases}
  B_{ij}^\beta=\sum_k(ij|kk)\,n_{k\beta},\\
  n_{k\beta}=E^\beta_{kk}.
 \end{cases}
 \label{eq:pure-rank}
\end{equation}
The two outer products give $r_g\leq2$, with equality precisely when both pairs $(A_{ij}^\alpha,\tau_{ij}^\alpha)$ and $(I,B_{ij}^\beta)$ are linearly independent. A nonzero pure four-orbital flip contains only same-spin terms paired with the spectator identity, so its rank is one. Each pure moving-spin label belongs to a single group and has dimension $r_g$.

To find the shared spectator dimension, let $\mathcal V_{\rm spec}$ be the sum of the pure $\alpha$ spectator row spaces in the independent basis $(I,n_{1\beta},\ldots,n_{n\beta})$. Define $C_{(ij),k}=(ij|kk)$ for $i<j$. Dropping the coefficient of $I$ projects each two-orbital row space onto the span of $C_{(ij),:}$ because $\tau_{ij}^\alpha\ne0$ in Eq.~\eqref{eq:pure-rank}. Pure four-orbital flips contribute only to the kernel. Rank--nullity gives
\begin{equation}
 d_{\rm spec}=\operatorname{rank}C+
      \dim\!\bigl(\mathcal V_{\rm spec}\cap\operatorname{span}\{I\}\bigr)
      \le n+1 .
 \label{eq:rank-spectator}
\end{equation}
Any nonzero pure four-orbital group makes the intersection one-dimensional. Interchanging spins gives the pure $\beta$ results. The relation $\sum_k n_{k\sigma}=m_\sigma I$ holds only after restriction to strings with $m_\sigma$ electrons and does not enter Eq.~\eqref{eq:rank-spectator}.

For the diagonal group, let $\mathcal J_{ij}=(ii|jj)$ and $n_{i\sigma}=E_{ii}^\sigma$. Equation~\eqref{eq:electronic} gives
\begin{equation*}
 H_0=D_\alpha\otimes I+I\otimes D_\beta+
     \sum_{ij}\mathcal J_{ij}\,n_{i\alpha}\otimes n_{j\beta}.
\end{equation*}
Each $D_\sigma$ collects the one-electron and same-spin diagonal terms and a share of $E_0$. The first two terms contribute one outer product each, and factoring $\mathcal J$ adds at most $\operatorname{rank}\mathcal J$ more. Thus
\begin{equation}
 r_0=\operatorname{rank}M_0\leq\operatorname{rank}\mathcal J+2\leq n+2 .
 \label{eq:diagonal-rank}
\end{equation}
The value $r_0=n+2$ reported by Li et al.~\cite{LiPauli} is attained if $\mathcal J$ is nonsingular and each $D_\sigma$ contains a nonzero quadratic term $n_{i\sigma}n_{j\sigma}$ with $i\ne j$. This ensures independence of $D_\sigma$ from $I,n_{1\sigma},\ldots,n_{n\sigma}$ on the full occupation space.

\section{Structural ranks for complex orbitals}
\label{sec:hv-complex-ranks}
For a mixed group $g=(x,y)$ with endpoints $x=\{p,q\}$ and $y=\{r,s\}$, the oriented hopping bases $(E_{pq}^\alpha,E_{qp}^\alpha)$ and $(E_{rs}^\beta,E_{sr}^\beta)$ give
\begin{equation}
 C_{xy}=\begin{pmatrix} A&B\\ \overline{B}&\overline{A}\end{pmatrix},
 \qquad A=(pq|rs),\qquad B=(pq|sr).
 \label{eq:bloch-mixed-block}
\end{equation}
The second row follows from $(pq|rs)^*=(qp|sr)$. Opposite hops act on disjoint source occupations, so their Pauli coefficient matrices $L_x,L_y$ have full column rank. Hence $M_g=L_x C_{xy} L_y^{\trans}$ gives $r_g=\operatorname{rank}C_{xy}$. Since $\det C_{xy}=|A|^2-|B|^2$, a nonzero block has rank one if $|A|=|B|$ and rank two otherwise.

For Bloch orbitals, set $\Delta_x=k_p-k_q$ and $\Delta_y=k_r-k_s$. Translating both electrons by a lattice vector $R$ multiplies the integrand of $A$ by $\exp[-\mathrm{i}(\Delta_x+\Delta_y)\cdot R]$. Translation invariance requires unit phase for every $R$ if $A\ne0$~\cite{McClain2017}. Reversing the second hop changes the sign of $\Delta_y$, so modulo reciprocal lattice vectors
\begin{equation}
 A\ne0\ \Longrightarrow\ \Delta_x+\Delta_y\equiv0,
 \qquad
 B\ne0\ \Longrightarrow\ \Delta_x-\Delta_y\equiv0.
 \label{eq:bloch-mixed-momentum}
\end{equation}
If $2\Delta_x\not\equiv0$ or $2\Delta_y\not\equiv0$, each nonzero block has exactly one nonzero integral among $A$ and $B$. That integral and its conjugate give a rank-two diagonal or antidiagonal block. When $2\Delta_x\equiv0$ and $\Delta_y\equiv\Delta_x$, both integrals are allowed and their moduli determine the rank.

For a fixed mixed $\alpha$ label $c$, the same injective map $L_x$ takes the column space of each $C_{xy}$ to that of $M_g$. Thus
\begin{equation}
 d_c^\alpha=\operatorname{rank}
   \bigl[\,C_{xy_1}\; C_{xy_2}\;\cdots\,\bigr].
 \label{eq:bloch-mixed-sharing}
\end{equation}
A single rank-two partner forces $d_c^\alpha=2$, as for any nonempty mixed label with $2\Delta_x\not\equiv0$ in a Bloch basis. If all nonzero blocks have rank one, each has column space spanned by $(1,\overline B/A)^{\trans}$. Hence $d_c^\alpha=1$ precisely when $\overline B/A$ is common to all such blocks. For a fixed $\beta$ label, concatenate $C_{xy}^{\trans}$ over $x$ instead. The rank-one directions are then $(1,B/A)^{\trans}$. For real orbitals $A=B\in\mathbb R$, so both axes recover the direction $(1,1)^{\trans}$ of Eq.~\eqref{eq:hopping}.

For a pure two-orbital flip, the spectator occupations can couple separately to $E_{ij}$ and $E_{ji}$. The one-body and same-spin terms pair with the spectator identity, giving rank at most three. The diagonal bound in Eq.~\eqref{eq:diagonal-rank} remains valid.

\section{Applying the shared factors to a CI vector}
\label{sec:hv-action}
Let $\mathcal S_\sigma$ contain all strings with $m_\sigma$ electrons and $\Omega\subseteq\mathcal S_\alpha\times\mathcal S_\beta$ denote the selected sector. For $g\ne0$, write $Q_\sigma=Q_{c_\sigma}^\sigma$ for the shared orthonormal basis. With $M_g$ padded by zeros on the aligned masks $Z_{c_\alpha}^\alpha\times Z_{c_\beta}^\beta$, we have
\begin{equation}
 M_g=Q_\alpha T_g Q_\beta^{\trans},\qquad
 T_g=Q_\alpha^\dagger M_g\overline{Q_\beta}.
 \label{eq:reconstruct}
\end{equation}
The directed edges for flip $x$ are $\mathcal E_x^\sigma=\{(s,t)\in\mathcal S_\sigma^2:t=s\oplus x\}$. For each target $t$, the unique candidate source $s=t\oplus x$ preserves particle number exactly when $2|s\land x|=|x|$, where $|\cdot|$ counts set bits.

Evaluate $\chi_c(s)_z=(-1)^{z\cdot s}$ for $z\in Z_c^\sigma$ on the source and set $\phi_c^\sigma(s)=(Q_c^\sigma)^{\trans}\chi_c(s)$. Suppressing the labels on $\phi^\sigma$, the amplitude for a pair of edges is
\begin{equation}
 K_g(a,b)=\chi_{c_\alpha}(a)^{\trans} M_g \chi_{c_\beta}(b)
         =\phi^\alpha(a)^{\trans}T_g\phi^\beta(b).
 \label{eq:edge-amplitude}
\end{equation}
Equation~\eqref{eq:edge-amplitude} uses ordinary transposes even for complex coefficients. For $M_0=W_{0\alpha}W_{0\beta}^{\trans}$, set $F_{0r}^\sigma(s)=\sum_z W_{0\sigma}[z,r](-1)^{z\cdot s}$ and $D(a,b)=\sum_{r=1}^{r_0}F^\alpha_{0r}(a)F^\beta_{0r}(b)$, with $D=0$ if the diagonal group is absent.

For each target $(a_t,b_t)\in\Omega$, test the joint source $(a_g,b_g)=(a_t\oplus p_g,b_t\oplus q_g)$ for membership in $\Omega$ to obtain
\begin{equation}
 y_{a_t,b_t}= D(a_t,b_t)v_{a_t,b_t}
   +\sum_{\substack{g\ne0\\(a_g,b_g)\in\Omega}}
      K_g(a_g,b_g)\,v_{a_g,b_g}.
 \label{eq:hv}
\end{equation}
Each $K_g$ sums the signed Pauli coefficients of Eq.~\eqref{eq:pauli-slice}. The source and target restrictions therefore implement $y=P_\Omega H P_\Omega v$, where $P_\Omega$ projects onto $\Omega$.

\section{Storage, work and repeated applications}
\label{sec:hv-cost}
Write $E_x^\sigma=|\mathcal E_x^\sigma|$ and $d_{g\sigma}=d_{c_\sigma}^\sigma$. The phase tables, coupling matrices and diagonal factors have sizes
\begin{equation}
\begin{aligned}
M_\Phi&=\sum_{\sigma,\,c=(x,\kappa)}E_x^\sigma d_c^\sigma,
&
M_T&=\sum_{g\ne0}d_{g\alpha}d_{g\beta},\\
M_D&=(|\mathcal S_\alpha|+|\mathcal S_\beta|)r_0.
\end{aligned}
 \label{eq:storage}
\end{equation}
The first sum runs over nondiagonal labels. Storing the first-layer factors separately for each group requires
\begin{equation}
 M_{\Phi,\mathrm{ind}}=\sum_{g\ne 0}r_g\left(E^\alpha_{p_g}+E^\beta_{q_g}\right).
 \label{eq:independent}
\end{equation}
For a spectator, $E_0^\sigma=|\mathcal S_\sigma|$. Table~\ref{tab:phase-counts} gives the counts underlying $M_{\Phi,\mathrm{ind}}/M_\Phi$ in Table~2 of the main text. They exclude coupling matrices, diagonal factors, indices, workspace and the two CI vectors of length $D_\Omega=|\Omega|$. The counts assume full tabulation, even if an implementation batches groups~\cite{LiPauli} or precomputes weights.

Write $S_\sigma=|\mathcal S_\sigma|=\binom{n}{m_\sigma}$. For a given $2j$-orbital flip, the source occupies $j$ of the flipped orbitals, giving $E_{2j}^\sigma=\binom{2j}{j}\binom{n-2j}{m_\sigma-j}$ edges. Conversely, each source allows $L_j^\sigma=\binom{m_\sigma}{j}\binom{n-m_\sigma}{j}$ such flips. Counting by mask and by source gives
\begin{equation}
 \binom{n}{2j} E_{2j}^\sigma=S_\sigma L_j^\sigma,\qquad j=1,2.
 \label{eq:phase-edge-count}
\end{equation}

\begin{table}[htbp]
  \centering
  \caption{Phase entries for $\mathrm{N}_2$ summed over both spin axes. Independent and shared counts use one set of factors per group and per single-spin label, respectively.}
  \label{tab:phase-counts}
  \small
  \setlength{\tabcolsep}{5pt}
  \begin{tabular}{@{}lrrrr@{}}
  \toprule
  & \multicolumn{2}{c}{All nondiagonal groups} & \multicolumn{2}{c}{Mixed groups only} \\
  \cmidrule(lr){2-3}\cmidrule(l){4-5}
  Basis & Independent & Shared & Independent & Shared \\
  \midrule
  STO-3G & 47\,568 & 10\,080 & 34\,608 & 5\,040 \\
  6-31G & 149\,398\,080 & 17\,418\,336 & 108\,684\,576 & 4\,900\,896 \\
  cc-pVDZ & 22\,772\,270\,928 & 1\,720\,829\,088 & 15\,593\,017\,440 & 348\,107\,760 \\
  cc-pVTZ & 96\,710\,391\,871\,632 & 2\,797\,329\,664\,800 & 53\,666\,439\,073\,632 & 286\,565\,534\,640 \\
  \bottomrule
  \end{tabular}
\end{table}

For $\mathrm{N}_2$/6-31G, $n=18$ and $m_\alpha=m_\beta=7$, so each two-orbital mask has $E_2=2\binom{16}{6}=16\,016$ edges per axis. The mixed counts are $2(3393)E_2$ for independent rank-one groups and $2(153)E_2$ for shared orbital pairs. Each moving axis has 24 pure two-orbital masks of rank two and 412 four-orbital masks of rank one. Sharing leaves their moving factors unchanged and reduces the spectator columns per axis from $2\cdot24+412$ to 17.

For real orbitals, each two-orbital mask contributes at most one mixed component and two moving-spin components for pure groups, and each four-orbital mask contributes at most one pure moving component. Combining Eq.~\eqref{eq:phase-edge-count} with the spectator bound in Eq.~\eqref{eq:rank-spectator} gives
\begin{align}
 M_\Phi &\le \sum_{\sigma=\alpha,\beta} S_\sigma
     \bigl(3L_1^\sigma+L_2^\sigma+n+1\bigr),
 \label{eq:phase-storage-bound}\\
 M_T &\le \binom{n}{2}^{2}
     +2(n+1)\left(2\binom{n}{2}+\binom{n}{4}\right).
 \label{eq:core-storage-bound}
\end{align}
The first term in Eq.~\eqref{eq:core-storage-bound} counts one scalar per pair of mixed masks. Each pure group needs at most $n+1$ entries per moving component, and either spin can move.

Let $f_\Omega=D_\Omega/(S_\alpha S_\beta)$. At fixed spin populations, $S_\sigma\sim n^{m_\sigma}/m_\sigma!$, $L_1^\sigma=O(n)$ and $L_2^\sigma=O(n^2)$. Dividing the bounds by $D_\Omega$ gives
\begin{equation}
 \frac{M_\Phi}{D_\Omega}=O\!\left(
     \frac{n^{2-m_\alpha}+n^{2-m_\beta}}{f_\Omega}\right),\qquad
 \frac{M_T}{D_\Omega}=O\!\left(
     \frac{n^{5-m_\alpha-m_\beta}}{f_\Omega}\right).
 \label{eq:relative-storage-scaling}
\end{equation}
Both ratios vanish if $m_\alpha,m_\beta>2$ and $f_\Omega$ stays bounded away from zero. For $m_\alpha=m_\beta=m$ under this condition, $M_\Phi/D_\Omega=O(n^{2-m})$.

For equal spin populations in the same spatial orbitals, let $S_\Gamma$ count strings of irrep $\Gamma$ on either axis. If all $h$ irreps are one-dimensional and self-inverse, the totally symmetric sector pairs strings of identical irrep. For a fixed point group, Cauchy--Schwarz gives the basis-independent bound
\begin{equation}
 f_\Omega=\frac{\sum_\Gamma S_\Gamma^2}{(\sum_\Gamma S_\Gamma)^2}
 \ge \frac{1}{h}.
 \label{eq:symmetric-sector-fraction}
\end{equation}

At fixed mask width the phase tables cost $O(\sum_{\sigma,c=(x,\kappa)}E_x^\sigma |Z_c^\sigma|d_c^\sigma)$ to build and can serve successive input vectors. For direct evaluation with these tables, let $\ell_g$ count valid edge pairs visited and $m_g$ count multiplications of a single-spin phase vector by the coupling matrix $T_g$ or its transpose. Both counts include repeated work across blocks or batches.

For a mixed group, reuse $T_g^{\trans}\phi^\alpha(a)$ across all compatible $\beta$ transitions. For pure groups, let $\Phi^\sigma[W,:]$ stack the transposed phase vectors for a batch $W$ of spectator strings. Form $\Phi^\beta[W,:]T_g^{\trans}$ for pure $\alpha$ and $\Phi^\alpha[W,:]T_g$ for pure $\beta$. The final dot product has length $k_g=d_{g\alpha}$ for pure $\alpha$ and $k_g=d_{g\beta}$ for pure $\beta$ or mixed groups. The work per product is
\begin{equation}
 O\!\left(D_\Omega\max(1,r_0)+
   \sum_{g\ne0}\big[m_g d_{g\alpha}d_{g\beta}+\ell_g k_g\big]\right).
 \label{eq:work}
\end{equation}
For real mixed groups, $k_g=1$. Before screening zero integrals or imposing spatial symmetry, each determinant has $1+L_1^\alpha+L_1^\beta+L_2^\alpha+L_2^\beta+L_1^\alpha L_1^\beta$ candidate destinations.

\section{SVD thresholds and numerical accuracy}

Each entry of $M_g$ is a Pauli coefficient in the grouped Hamiltonian expansion. Under an overall rescaling, $\sigma_k(\lambda M_g)=|\lambda|\sigma_k(M_g)$, so the absolute threshold must scale by $|\lambda|$ to retain the same numerical rank. If all singular values not exceeding $\tau$ are discarded, the omitted matrix $\Delta M_g$ satisfies $|\Delta M_g[z,w]|\leq\|\Delta M_g\|_2\leq\tau$~\cite{GolubVanLoan2013}. For a Hermitian Pauli string $P$, a coefficient perturbation $\delta c_P$ changes the energy expectation of a normalized state by at most $|\delta c_P|$, since $\|P\|_2=1$. The combined Hamiltonian perturbation $\delta H$ bounds the change in the FCI ground-state energy through $|\delta E_{\rm FCI}|\leq\|P_\Omega\delta H P_\Omega\|_2$. Thus, the coefficient threshold alone does not provide the same bound on the total energy error.

The first-layer SVD threshold of $10^{-12}$~Ha is two orders of magnitude below the $10^{-10}$~Ha energy convergence tolerance used by default in PySCF direct FCI~\cite{PySCFDirectFCI} and in the valence FCI calculations on $\mathrm{Mg}_2$ by Yuwono et al.~\cite{Yuwono2020}.

The diagonal rank bound in Eq.~\eqref{eq:diagonal-rank} provides a separate numerical check. For a 73-orbital P-cluster Hamiltonian, the 75th and 76th singular values of $M_0$ in double precision were $3.86\times10^{-4}$ and $7.70\times10^{-12}$~Ha, respectively. The threshold used for the stand-alone product benchmarks, $\tau=10^{-12}$~Ha, would retain at least 76 components, exceeding the bound $n+2=75$. Using $\tau=10^{-11}$~Ha for this separate check recovered $r_0=75$.

\section{Operator preparation and validation}
\label{sec:independent-hv}

\paragraph{Operator preparation.}
For validation, storage counts and stand-alone timings, BinSim screened the scalar offset and input integrals at $10^{-12}$~Ha before antisymmetrization and Jordan--Wigner mapping. It applied the same absolute threshold to the resulting Pauli coefficients and the first SVD. For each matrix in the second SVD the threshold was $64\epsilon_{\rm mach}\sigma_{\max}$, with $\epsilon_{\rm mach}$ the double-precision machine epsilon and $\sigma_{\max}$ the largest singular value of that matrix. Compilation applied no additional elementwise cutoff to the factors.

For the $\mathrm{N}_2$ storage counts in Table~2 of the main text, the restricted Hartree--Fock energy tolerance was $10^{-10}$~Ha. For the five validation cases in Table~1, we reused the integrals and compiled BinSim operators from the single-thread benchmarks (Section~\ref{sec:cpu-measurements}).

\paragraph{Full-vector comparison.}
For each molecule, we verified that the symmetry blocks and the $\alpha$ and $\beta$ occupation strings within each block appeared in the same order in both programs. We generated one real vector as described in Section~\ref{sec:cpu-measurements}, normalized it once in double precision and shared the same read-only array between BinSim and PySCF~\cite{Sun2018,Sun2020}. Each program formed one complete product on an AMD EPYC 9A14 node using 48 physical cores and single-threaded BLAS.

We subtracted the two products component by component without normalizing either output. We accumulated squared differences in blocks of up to $2^{20}$ coefficients and took the square root of the total to obtain the two-norm in hartree.

\section{Stand-alone CPU product benchmarks}
\label{sec:cpu-measurements}

\paragraph{Molecular inputs.}
For Figure~2 and Table~3 of the main text, we used a restricted Hartree--Fock (RHF) energy tolerance of $10^{-11}$~Ha in PySCF. The values of $(m_\alpha,m_\beta,n)$ were $(13,13,19)$ for $\mathrm{CH_3OOH}$, $(11,11,18)$ for $\mathrm{CH_3CN}$, $(5,5,22)$ for $\mathrm{CH_4}$, $(5,5,24)$ for $\mathrm{H_2O}$ and $(8,8,18)$ for $\mathrm{O}_2$. We zeroed symmetry-forbidden integrals for methane, water, acetonitrile and oxygen before either program read them. For $\mathrm{N}_2$, we regenerated the integrals using the geometry and sector in Section~3.3 of the main text. The file \texttt{cpu-inputs.json} lists the six geometries in angstroms, orbital counts and symmetry sectors.

\paragraph{Execution.}
For each program and thread count, we ran one process on a dedicated dual-socket AMD EPYC 9755 node with local NUMA allocation and single-threaded BLAS. We pinned one OpenMP thread per physical core, filling groups of eight cores sharing an L3 cache and using the second socket only after filling the first. The nitrogen scan used 1, 2, 4 and every multiple of 8 through 256 threads.

For each 64-bit output $r$ of MT19937-64 (seed 2026), we formed a uniform random coefficient $2^{-52}\lfloor r/2^{11}\rfloor-1$ in $[-1,1)$. We filled the vector in ascending order of $\alpha$ irreducible representation and occupation masks, with the $\beta$ index varying fastest. For the timings, each program independently normalized its input in double precision. BinSim reused this vector. PySCF normalized each output, including the warmup result, for the next call. Normalization and reference checks were outside the timed intervals.

For validation and timing, we added $E_0/(m_\alpha+m_\beta)$ to each diagonal one-electron integral in PySCF and called \texttt{absorb\_h1e} with a factor of $1/2$. With the initial link tables ready, we timed the complete \texttt{contract\_2e} call in \texttt{direct\_spin1\_symm}, including reordering, symmetry filtering of links, contraction, and output allocation and assembly. In $C_1$, the routine also packs and restores the full vector.

After both offline SVDs, the BinSim preparation timer covered loading the compiled operator, building transition tables, allocating workspace and vectors, initializing the input and checking thread placement. BinSim reused the output allocation throughout.

\paragraph{Pure-spin and diagonal contributions.}
BinSim packed up to 32 spectator $\beta$ strings at a time for the pure $\alpha$ stage. A local transpose gave the pure $\beta$ stage the same layout with up to 32 spectator $\alpha$ strings. The spectator identity mapping was implicit.

For each pure two-orbital flip, BinSim precomputed a fixed edge weight and a spectator field. The kernel multiplied the field by the moving string's hopping sign and added the fixed weight. For pure four-orbital flips, BinSim stored source indices and weights for nonzero transitions, grouping up to four target rows with overlapping source indices to reuse input coefficients.

The transposed pure $\beta$ stage added the diagonal term of Eq.~\eqref{eq:hv} once per determinant using
\[
 D(a,b)=A(a)+B(b)+\sum_{j\in\mathrm{occ}(b)} F_j(a),
\]
where $A$ and $B$ collect the single-spin terms and the scalar offset. At fixed $a$ the cross-spin term in $H_0$ is linear in the occupations of $b$. BinSim obtained $F_j(a)$ from the diagonal factors using $(-1)^{b_j}=1-2b_j$. For each batch of $\alpha$ strings, the kernel tabulated subset sums of these fields over small groups of $\beta$ orbitals. The bits of $b$ selected one sum per group.

\paragraph{Mixed-spin contraction.}
For real orbitals the two scalar phases in Eq.~\eqref{eq:edge-amplitude} have constant magnitudes on allowed transitions. During preparation, BinSim combined these magnitudes with the coupling to form
\[
 w_g^\pm=\pm T_g\,|\phi^\alpha(a)|\,|\phi^\beta(b)|.
\]
With the basis signs of Section~\ref{sec:hv-ranks}, $\phi^\sigma=\sqrt{2}\,f$ on each axis (Eq.~\eqref{eq:hopping-phase}), so $w_g^\pm=\pm J_{ij,kl}$.

For each $\alpha$ channel, the sign of the $\alpha$ phase selected one of two stored weight rows of opposite sign, with $\beta$ channels grouped by symmetry change. For up to eight target $\alpha$ rows at a time, the kernel summed over source $\alpha$ rows for each $\beta$ transition using double-precision fused multiply--add operations. It applied the $\beta$ sign when adding each sum to a thread-local column buffer, then transposed the buffer and added it to the output. Task dependencies fixed the update order for each target row within a given execution plan.

\paragraph{Time and memory measurements.}
We timed the three BinSim stages individually and measured the full wall time including packing, local transposes, synchronization and output accumulation. The stages shared workspace. On two sockets BinSim replicated selected four-orbital transition tables and mixed-spin indices and weights. We recorded peak process RSS immediately after the timed calls. It includes memory used during preparation ($1~\mathrm{GiB}=2^{30}$ bytes).

At each thread count we averaged three timed calls after one warmup. If the longest timed call exceeded 1.10 times the shortest, we repeated the measurement on the original node with the same binding and used the last complete triplet. For nitrogen, PySCF required two repeats at 112 threads and one at 136, and BinSim required one at 232.

\paragraph{Sensitivity to the reference contraction.}
We also optimized the PySCF contraction without changing the integral convention or CI layout. On one thread it reused offsets in the $\beta$ excitation list and accumulated the $\alpha$ contribution directly in the output. On multiple threads it shared filtered link tables, cleared output rows on first use and reduced only the rows written by each thread. On each call the largest orbital-pair block dimension across irreducible representations set a common $\beta$ panel width of 160, 320 or 480 columns.

\begin{table}[htbp]
  \centering
  \caption{Mean wall times (s) per complete product for our optimized PySCF contraction (Optimized) and BinSim. Speedup is the ratio of unrounded times (Optimized/BinSim) at the same thread count. Inputs and sectors match Figure~2 and Table~3 of the main text.}
  \label{tab:optimized}
  \small
  \setlength{\tabcolsep}{4pt}
  \begin{tabular}{@{}lrrrrrr@{}}
  \toprule
  & \multicolumn{3}{c}{1 thread} & \multicolumn{3}{c}{256 threads} \\
  \cmidrule(lr){2-4}\cmidrule(l){5-7}
  System & Optimized & BinSim & Speedup & Optimized & BinSim & Speedup \\
  \midrule
  $\mathrm{CH_{3}OOH}$ & 1152.53 & 274.21 & $4.20\times$ & 9.77053 & 1.89046 & $5.17\times$ \\
  $\mathrm{CH_{3}CN}$ & 405.82 & 78.26 & $5.19\times$ & 3.59270 & 0.56742 & $6.33\times$ \\
  $\mathrm{CH_{4}}$ & 133.62 & 19.47 & $6.86\times$ & 1.37180 & 0.13754 & $9.97\times$ \\
  $\mathrm{H_{2}O}$ & 525.65 & 66.56 & $7.90\times$ & 4.66235 & 0.46147 & $10.10\times$ \\
  $\mathrm{O_{2}}$ & 81.83 & 15.92 & $5.14\times$ & 1.42055 & 0.11885 & $11.95\times$ \\
  $\mathrm{N_{2}}$ & 42.69 & 6.09 & $7.00\times$ & 0.73268 & 0.04785 & $15.31\times$ \\
  \bottomrule
  \end{tabular}
\end{table}

The optimized runs, including the full $\mathrm{N}_2$ scan, used the same sampling, input updates and thread binding as the standard runs. We repeated measurements at 72 and 240 threads for $\mathrm{N}_2$ and at 256 for $\mathrm{CH_3OOH}$. BinSim was faster for all six molecules at both thread counts in Table~\ref{tab:optimized}.

\FloatBarrier
\paragraph{SVD1 and SVD2.}
SVD1 evaluated the spin-string factors for each group during each product. SVD2 reused precomputed transitions and shared phase tables. Both used the same integrals for each molecule in Table~\ref{tab:svd-pairs} (RHF tolerance $10^{-10}$~Ha, \texttt{svd-inputs.json}). We zeroed symmetry-forbidden integrals for $\mathrm{C_2H_6}$ and $\mathrm{C_2H_2}$.

For each molecule, the four runs followed the order SVD1, SVD2, SVD2, SVD1 on the same node with identical thread placement. Each run started from the same normalized random vector (seed 2026) and used each normalized output as the next input. We averaged calls 2--6 of both runs per method, excluding setup and normalization.

\begin{table}[htbp]
  \centering\small
  \caption{Mean time per product and peak RSS on 192 AMD EPYC 9A14 cores. Speedup is the SVD1/SVD2 time ratio. The last column gives the SVD2/SVD1 ratio of peak RSS, using the larger peak of each pair of runs.}
  \label{tab:svd-pairs}
  \setlength{\tabcolsep}{3pt}
  \begin{tabular}{@{}llcrrrrrrr@{}}
  \toprule
  & & & & \multicolumn{2}{c}{Time (s)} & & \multicolumn{2}{c}{Peak RSS (GiB)} & \\
  \cmidrule(lr){5-6}\cmidrule(lr){8-9}
  System & Basis & Sector & CI dimension & SVD1 & SVD2 & Speedup & SVD1 & SVD2 & Ratio \\
  \midrule
  $\mathrm{C_{2}H_{4}}$ & STO-3G & $D_{2h}(A_g)$ & $1.13\times10^{6}$ & 0.04958 & 0.004771 & $10.39\times$ & 0.0551 & 0.0654 & 1.19 \\
  $\mathrm{C_{2}}$ & 6-31G & $D_{2h}(A_g)$ & $4.31\times10^{7}$ & 0.9203 & 0.3026 & $3.04\times$ & 0.695 & 0.843 & 1.21 \\
  $\mathrm{C_{2}H_{6}}$ & STO-3G & $C_{2h}(A_g)$ & $3.27\times10^{7}$ & 0.9660 & 0.3076 & $3.14\times$ & 0.541 & 0.703 & 1.30 \\
  $\mathrm{N_{2}}$ & 6-31G & $D_{2h}(A_g)$ & $1.27\times10^{8}$ & 2.692 & 0.9125 & $2.95\times$ & 1.95 & 2.24 & 1.15 \\
  $\mathrm{O_{2}}$ & 6-31G & $D_{2h}(A_g)$ & $2.39\times10^{8}$ & 5.507 & 1.973 & $2.79\times$ & 3.63 & 4.00 & 1.10 \\
  $\mathrm{HCN}$ & 6-31G & $C_{2v}(A_1)$ & $1.50\times10^{9}$ & 65.45 & 32.88 & $1.99\times$ & 22.5 & 24.0 & 1.06 \\
  $\mathrm{C_{2}H_{2}}$ & 6-31G & $D_{2h}(A_g)$ & $3.64\times10^{9}$ & 123.9 & 61.55 & $2.01\times$ & 54.3 & 57.0 & 1.05 \\
  \bottomrule
  \end{tabular}
\end{table}

\FloatBarrier
\section{Orbital and CI optimization for \texorpdfstring{$\mathrm{Cr}_2$}{Cr2}}
\label{sec:cr2}

\paragraph{Active spaces.}
Each run started from an independent restricted Hartree--Fock calculation ($10^{-9}$~Ha tolerance) for neutral $\mathrm{Cr}_2$ on the $z$ axis at 0 and 1.68~\AA{} with spherical cc-pVDZ functions~\cite{Balabanov2005,Balabanov2006}. Of the 86 orbitals in PySCF order, 1--18 were doubly occupied and 19--38 or 19--42 initially active, leaving 48 or 44 external orbitals. Orbitals 39--42 had symmetries $B_{3u}$, $A_g$, $B_{1u}$ and $A_g$, respectively. With no frozen orbitals, $D_{2h}$ symmetry allowed 346 and 358 independent rotations. We targeted one $A_g$ root with six active electrons per spin ($M_S=0$), starting from the determinant of lowest diagonal energy in that sector.

\paragraph{Orbital optimization.}
Our one-step CASSCF driver based on PySCF~\cite{Sun2017CASSCF,Sun2020} followed the initial complete active space CI (CASCI) solve with up to 50 macroiterations of at most four microiterations each. Between orbital steps, it approximated the CI response in a four-dimensional Krylov space and updated the one- and two-particle density matrices. In these runs each response evaluation required four $Hv$ calls. When a macroiteration reached the fourth microiteration, the driver skipped the response at that step. At the end of each macroiteration it transformed the integrals to the rotated orbitals and solved the new CASCI problem to convergence.

\begin{figure}[htbp]
  \centering
  \includegraphics[width=\linewidth]{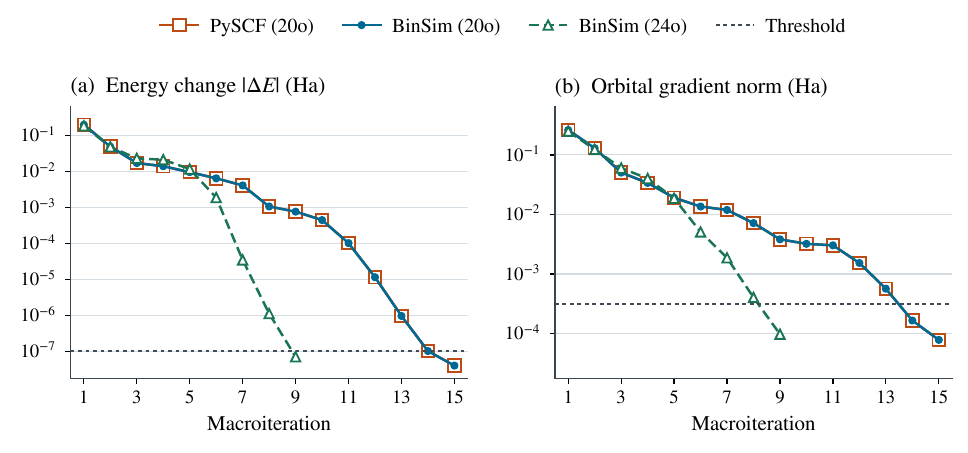}
  \caption{Convergence of $\mathrm{Cr}_2$/cc-pVDZ CASSCF with 12 electrons in 20 or 24 active orbitals. (a) Absolute change $|\Delta E_{\rm tot}|$ in total energy from the preceding CASCI solution. (b) Orbital gradient norm at the start of each macroiteration. Dashed lines mark the convergence thresholds.}
  \label{fig:cr2}
\end{figure}

After CI convergence we required $|\Delta E_{\rm tot}|<10^{-7}$~Ha, an orbital gradient norm below $3.1623\times10^{-4}$~Ha at the first microiteration, $\|\Delta\gamma_{\rm act}\|_F<9.4868\times10^{-4}$ for the active one-particle density matrix, and $\max_{i<j}|U_{ij}|<0.01$ for the orbital rotation matrix. At macroiteration 14 both 20-orbital runs met the gradient criterion but missed the energy threshold (Figure~\ref{fig:cr2}).

\paragraph{CI solver and contractions.}
The parallel Davidson solver~\cite{Davidson1975} required $|\Delta E_{\rm CI}|<10^{-10}$~Ha and a residual norm below $10^{-7}$~Ha, with a linear dependence threshold of $10^{-18}$.

The 670~GiB budget accommodated all 20 requested Davidson vectors in memory for the 20-orbital runs. With 24 orbitals, the limit was 18 vectors in the initial CASCI solve and 17 thereafter.

\begin{samepage}
Both contractions operated on the packed $A_g$ vector ordered by $\alpha$-string symmetry with the $\beta$ index varying fastest. The driver incorporated the one-electron term using \texttt{absorb\_h1e} with a factor of $1/2$. It checked that the resulting orbital-pair matrix $G$ satisfied $\max|G-G^\trans|\leq10^{-9}$~Ha and replaced it by $(G+G^\trans)/2$. The largest elementwise change was $2.67\times10^{-11}$~Ha.\par
\end{samepage}

The reference interface cached the spin-string links and called the standard PySCF contraction \texttt{FCIcontract\_2e\_symm1}~\cite{Sun2018,Sun2020}. For each block of up to 160 $\beta$ strings, it cleared and reduced thread-local output buffers spanning the block's $\alpha$ rows.

In the sector with 12 active electrons, the symmetrized tensor $G$ defines the active Hamiltonian
\[
 H_{\rm act}=\sum_{pqrs}G_{pqrs}E_{pq}E_{rs},
 \qquad E_{pq}=\sum_\sigma E^\sigma_{pq}.
\]
Normal ordering gives the form of Eq.~\eqref{eq:electronic} with $E_0=0$, $h_{ps}=\sum_q G_{pqqs}$ and effective two-electron coefficients $V_{pqrs}=2G_{pqrs}$ in place of $(pq|rs)$. The total Hamiltonian is $H_{\rm act}+E_{\rm core}I$, where $E_{\rm core}$ includes the inactive-electron energy and nuclear repulsion.

BinSim tabulated all allowed transitions once, even for initially zero integrals. Each update used $h$ and antisymmetrized $V$ for same-spin diagonal and single-excitation weights, direct Coulomb sums over occupied orbitals for spectator fields, and signed integral differences for same-spin doubles. Mixed doubles used Coulomb integrals with the signs in Eq.~\eqref{eq:hopping-phase}.

With 20 orbitals (16 CASCI solves and 42 CI response calculations), BinSim spent 0.517~s building tables and 9.537~s on 58 weight updates. With 24 orbitals (10 solves and 25 response calculations), construction took 2.017~s and 35 updates took 3.342~s. The counts include the initial fill. These times cover only the native BinSim routines. The driver also checked the integrals and converted them to $h$ and $V$ within the full $Hv$ timing.

\paragraph{Timing and verification.}
Each configuration ran once without warmup on a dedicated node using one process, 256 pinned threads and the EPYC 9755 settings of Section~\ref{sec:cpu-measurements}. Table~4 of the main text gives the wall time for \texttt{mc.kernel()} and peak RSS at return. We averaged all \texttt{contract\_2e} calls during that interval, including output allocation, first-call setup and weight updates.

After timing, we regenerated the final integrals and checked $\|H_{\rm act}c-(E_{\rm tot}-E_{\rm core})c\|_2$ with the same contraction. Rayleigh quotients including $E_{\rm core}$ agreed with total energies to within $5.5\times10^{-12}$~Ha. Only the 20-orbital comparison used two independent contractions.

\begingroup
\raggedright
\setstretch{1.45}
\setlength{\bibsep}{3pt}
\bibliography{references}
\endgroup